\ifx\XeTeXrevision\undefined\pdfoutput=1\fi
\documentclass[final,5p,times,twocolumn]{elsarticle}

\usepackage{iftex}
\ifXeTeX
  \usepackage{fontspec}
\fi
\usepackage{amsmath,amssymb,amsfonts}
\usepackage{graphicx}
\usepackage{booktabs}
\usepackage{multirow}
\usepackage{array}
\usepackage{caption}
\usepackage[hyphens]{url}

\usepackage{microtype}
\usepackage[hidelinks]{hyperref}
\biboptions{sort&compress}
\journal{Advanced Engineering Informatics}

\makeatletter
\def\ps@pprintTitle{%
  \let\@oddhead\@empty
  \let\@evenhead\@empty
  \let\@oddfoot\@empty
  \let\@evenfoot\@oddfoot
}
\makeatother

\begin{document}

\begin{frontmatter}

\title{QUBO-Based Sparse-View Selection for Industrial CT}

\author[inst1]{Ao Wang\fnref{fn1}}
\author[inst1]{Yujie Liu\fnref{fn1}}
\author[inst1]{Yikuang Yuluo}
\author[inst1]{Shuangyang Zhong}
\author[inst1]{Haijun Yu}
\author[inst1,inst2]{Yixing Huang\corref{cor1}}

\fntext[fn1]{These authors contributed equally to this work.}
\cortext[cor1]{Corresponding author. Email address: \href{mailto:huangyx@pku.edu.cn}{\texttt{huangyx@pku.edu.cn}}}

\address[inst1]{Institute of Medical Technology, Peking University Health Science Center, Beijing, China}
\address[inst2]{Beijing Key Laboratory of Intelligent Neuromodulation and Brain Disorder Treatment, Beijing, China}

\begin{abstract}
The inspection throughput of industrial computed tomography (CT) is limited by the number of required projections. Selecting a small subset of informative views from many candidates is a combinatorial optimization problem, and the runtime of existing reconstruction-error-driven methods grows rapidly as the view budget increases. This paper proposes a quadratic unconstrained binary optimization (QUBO)-based sparse-view selection method (Q-SVS). Starting from the reconstruction error, we derive an explicit QUBO loss function in which the linear term captures single-view information and the quadratic term captures pairwise view redundancy, with all view weights solved once by minimizing the expected reconstruction error. To satisfy the fixed view count without quadratic penalty terms, we design a cardinality-preserving classical simulated annealing solver and a penalty-free mapping for coherent Ising machines, completing the first physical execution of three-dimensional CT view selection on a 550-spin coherent Ising machine. Across two simulated phantoms and one real metallic fuel nozzle, the classical solver reduces the mean reconstruction error by 0.5\%--1.7\% relative to the strongest baseline, while the physical hardware stays within 1.3\% of the classical solver. With only 40 hardware-selected views (3.8\% of the full scan), all 36 cooling holes of the nozzle are correctly segmented, compared with 17 segmented holes under uniform sampling. Optical evolution on the coherent Ising machine takes 16.7--27.1~ms, which is 13--32 times faster than classical simulated annealing and up to about 460 times faster than a C++ implementation of the strongest baseline.
\end{abstract}


\end{frontmatter}

\section{Introduction}

Industrial computed tomography (CT) reveals the three-dimensional internal structure of manufactured parts without destructive testing and is widely used for defect inspection and dimensional metrology~\cite{dechiffre2014}. As additive manufacturing introduces complex internal channels, thin walls, and micro-holes, CT becomes a primary tool for verifying internal part quality~\cite{han2025}. To maintain reconstruction fidelity, circular cone-beam scans typically acquire hundreds to thousands of projections, making scan time a bottleneck in batch inspection. Reducing the number of projections directly accelerates acquisition, yet under sparse sampling the reconstruction quality depends strongly on which views are kept because industrial parts are geometrically anisotropic and different projection directions carry unequal information~\cite{fischer2016}.

Industrial inspection has an important structural advantage: the parts under test usually belong to the same nominal design, so the reference geometry is known before scanning from either a computer-aided design (CAD) model or a dense scan of a standard part. Scan trajectories therefore do not need to be chosen blindly during acquisition; instead, they can be planned once from the prior geometry and reused across an entire batch. Planning observation poses from prior models is well studied in laser scanning and unmanned aerial vehicle (UAV) photogrammetry~\cite{wakisaka2019,noichl2024,liang2025}. In industrial CT, given a reference geometry and a view budget $K$, the corresponding problem is to select the $K$ views from $M$ candidates that minimize the reconstruction error.

Existing CT view selection methods fall into two broad categories. The first category ranks views using geometric completeness, edge alignment, or linear subspace criteria~\cite{fischer2016,herl2020,herl2021,lin2024,schneider2026,chaturantabut2010,manohar2018,bussy2023}. These methods are fast to evaluate, but their objectives are only indirectly tied to reconstruction accuracy. The second category directly targets reconstruction error, represented by view covariance loss selection (VCLS)~\cite{lin2026vcls}. VCLS approximates reconstruction error through the view covariance loss (VCL), defined as the least-squares fitting residual of single-view backprojections to the reference volume. Because the view weights are coupled to the chosen subset, evaluating each candidate subset requires solving a $K \times K$ linear system. This coupling causes two difficulties. First, the search cost grows rapidly with $K$; since subset selection for least squares is NP-hard~\cite{natarajan1995}, practical implementations rely on local search, which introduces run-to-run variability. Second, the subset-dependent matrix inversion prevents expressing the objective in an explicit quadratic form, excluding fast quadratic solvers and dedicated optimization hardware.

The two central factors of view selection, namely how much information a single view provides and how much information two views share, correspond naturally to the linear and quadratic terms of a quadratic unconstrained binary optimization (QUBO) model, which is mathematically equivalent to the Ising model~\cite{lucas2014,glover2022}. Expressing view selection as a QUBO enables both mature annealing algorithms and physical Ising hardware such as coherent Ising machines (CIMs)~\cite{mohseni2022}. A CIM is an optical quantum computing device that encodes binary variables in optical pulses and searches for low-energy states through parallel optical evolution on the millisecond scale, with hardware sizes scaling from 100 to 100,000 spins~\cite{mcmahon2016,inagaki2016,honjo2021}. Currently, no existing work solves three-dimensional CT view selection on a physical CIM.

Realizing this approach requires solving two problems. First, a reliable QUBO loss must be derived directly from reconstruction error. Poorly calibrated view weights upset the balance between linear and quadratic terms, and our ablation results confirm that simple weights ignoring inter-view overlap cause view selection to fail. Existing QUBO formulations for subset selection and CT acquisition planning rely on heuristic criteria such as mutual information, edge quality, or angular spacing together with manually tuned trade-off coefficients~\cite{otgonbaatar2021,mucke2023,fuchs2023,prjamkov2024}, which have no direct link to three-dimensional reconstruction error. Second, the selected subset must contain exactly $K$ views. The standard approach adds a quadratic penalty term, but penalty coefficients are difficult to tune and consume dynamic range on finite-precision Ising hardware~\cite{sevenants2025}.

To address these challenges, this paper proposes QUBO-based sparse-view selection (Q-SVS), whose workflow appears in Fig.~\ref{fig:framework}. Starting from the reconstruction error, we derive an explicit QUBO objective termed the Q-SVS loss. Its linear term measures single-view information and its quadratic term measures pairwise redundancy, both linked by a single set of view weights. Minimizing the expected reconstruction error over all $K$-view subsets yields these weights in closed form via a single linear system. At the solving stage, we avoid quadratic penalty terms by designing cardinality-preserving classical simulated annealing (SA) and a penalty-free CIM mapping, followed by physical execution on a 550-spin CIM. Experiments confirm that hardware selection matches classical accuracy while completing optical evolution in tens of milliseconds, running 13--32 times faster than classical SA.

The main contributions of this work are threefold. First, we develop a parameter-free QUBO formulation derived directly from three-dimensional reconstruction error, obtaining view weights in closed form through expected-error minimization so that single-view information and inter-view redundancy are balanced without training data or manual trade-off coefficients. Second, we design penalty-free fixed-cardinality solvers for both classical and finite-precision optical platforms, combining $O(1)$ incremental swap-based SA on a CPU with a single convex-relaxation linear bias and multi-reference-spin mapping for 8-bit hardware. Third, we present the first physical CIM validation of practical three-dimensional industrial CT view selection on a 550-spin device, completing optical evolution in 16.7--27.1~ms (13--32 times faster than classical SA) and segmenting all 36 cooling holes of a real metallic nozzle using only 3.8\% of the full-scan views.

The remainder of this paper is organized as follows. Section~2 reviews related work, Section~3 details the Q-SVS formulation and solvers, Section~4 presents experimental results and ablation studies, Section~5 discusses inspection planning implications and optical quantum scaling, and Section~6 concludes the paper.

\section{Related Work}

\subsection{Prior-Model-Based Inspection and Scan Planning}

Using nominal design models to plan sensor placements is an established strategy in engineering inspection. In terrestrial laser scanning, researchers formulate station placement as integer programming over coarse or existing three-dimensional models to reduce the number of stations while meeting coverage and incidence-angle requirements~\cite{wakisaka2019,noichl2024}. In UAV photogrammetry, viewpoint optimization improves three-dimensional building reconstruction quality~\cite{liang2025}, and combining CAD models with laser scanning supports dimensional quality control of large structures~\cite{kim2024}. These methods target visible surfaces, where viewpoint utility depends primarily on line-of-sight coverage. X-ray CT behaves differently: every projection penetrates the entire volume, so the value of a view depends on its contribution to volumetric reconstruction and its overlap with other views, requiring dedicated evaluation criteria.

\subsection{View Selection for Industrial CT}

Early industrial CT trajectory planning builds on Tuy's data completeness condition~\cite{tuy1983}, combining part geometry, ray attenuation, and local completeness metrics to optimize multi-axis or robotic scan trajectories~\cite{fischer2016,herl2020,herl2021}. Recent studies extend this direction by formulating discrete completeness as integer programming with optimality gaps~\cite{schneider2024}, introducing a softened Tuy criterion with greedy approximation guarantees and mixed-integer bounds~\cite{schneider2026soft}, and applying gradient-based optimization over continuous poses~\cite{schneider2026}. Edge-projection methods select views based on alignment between part edges and X-ray paths~\cite{lin2024}. Because these criteria optimize geometric coverage, their relation to reconstruction error remains indirect. A separate line of work adapts reduced-order modeling and sparse sensing, applying the discrete empirical interpolation method (DEIM)~\cite{chaturantabut2010} and column-pivoted QR factorization~\cite{manohar2018} to prior-based CT view selection~\cite{bussy2023}. Although computationally efficient, these sequential methods select views that span a projection subspace without modeling the joint reconstruction error of the full subset. Deep reinforcement learning~\cite{wang2024} and task-specific learnable sampling~\cite{yang2025} adapt views to specific imaging tasks, but they require training data or online interaction during scanning.

Directly targeting reconstruction error, VCLS~\cite{lin2026vcls} defines the VCL from the least-squares residual of single-view backprojections, randomly subsampling candidate views at each iteration and accepting swaps that decrease VCL. Its extension, the expected view covariance loss, jointly optimizes part orientation and scan angles~\cite{lin2026evcl}. Because VCLS refits the view weights for every candidate evaluation, its computational cost rises sharply with the view budget and the objective cannot be written in explicit quadratic form. Our method also represents each view by its single-view backprojection, but it derives an explicit QUBO loss directly from expected reconstruction error, reducing each swap evaluation to constant time and enabling direct execution on a CIM.

\subsection{QUBO Modeling and Ising Machine Solving}

QUBO provides a unified formulation for discrete combinatorial optimization~\cite{lucas2014,glover2022} and appears in multi-view synchronization~\cite{birdal2021}, shape matching~\cite{benkner2021,meli2025}, hyperspectral band and feature selection~\cite{otgonbaatar2021,mucke2023}, wireless resource allocation~\cite{otsuka2024}, and transportation digital twins~\cite{zhang2025}, with engineering informatics beginning to assess its broader potential~\cite{ploennigs2026}. CIMs encode spins in optical parametric oscillator pulses and natively support dense all-to-all couplings, scaling from 100 to 100,000 spins~\cite{mcmahon2016,inagaki2016,honjo2021}. Because candidate CT views exhibit widespread pairwise correlations, their coupling matrix is dense and aligns well with this hardware architecture. Within tomography, several studies cast image reconstruction itself as a QUBO solved on quantum annealers or CIMs~\cite{nau2023,jun2023,wang2026,wang2026die}; however, image intensities are continuous and require binary encoding, whereas view selection is inherently binary. Recent studies explore quantum computing for CT projection acquisition by building heuristic QUBO objectives from edge quality and view redundancy~\cite{fuchs2023,prjamkov2024,damm2023}. By contrast, Q-SVS derives a parameter-free QUBO loss directly from reconstruction error and executes three-dimensional CT view selection on a physical CIM for the first time.

Enforcing a fixed view count introduces an equality constraint. Conventional QUBO formulations incorporate this constraint via a quadratic penalty~\cite{lucas2014,glover2022}: an insufficient penalty violates the constraint, while an excessive penalty obscures the original objective. On optical Ising machines with finite coupling precision, this trade-off is particularly severe~\cite{sevenants2025}. Recent studies address constrained Ising optimization through Lagrangian formulations~\cite{ohzeki2020}, augmented Lagrangian schemes~\cite{djidjev2023}, penalty-free reformulations~\cite{jiang2026}, coefficient-range compression for 8-bit CIMs~\cite{radons2026}, and block decomposition~\cite{he2026}. Our hardware mapping likewise replaces quadratic penalties with a linear bias, yet it computes that bias once from a continuous relaxation without iterative hardware-CPU loops and keeps inter-view couplings unchanged. On classical processors, our cardinality-preserving swap annealing corresponds to magnetization-conserving Kawasaki dynamics in statistical physics~\cite{kawasaki1966}.

\section{Method}

\begin{figure*}[t]
  \centering
  \includegraphics[width=\textwidth]{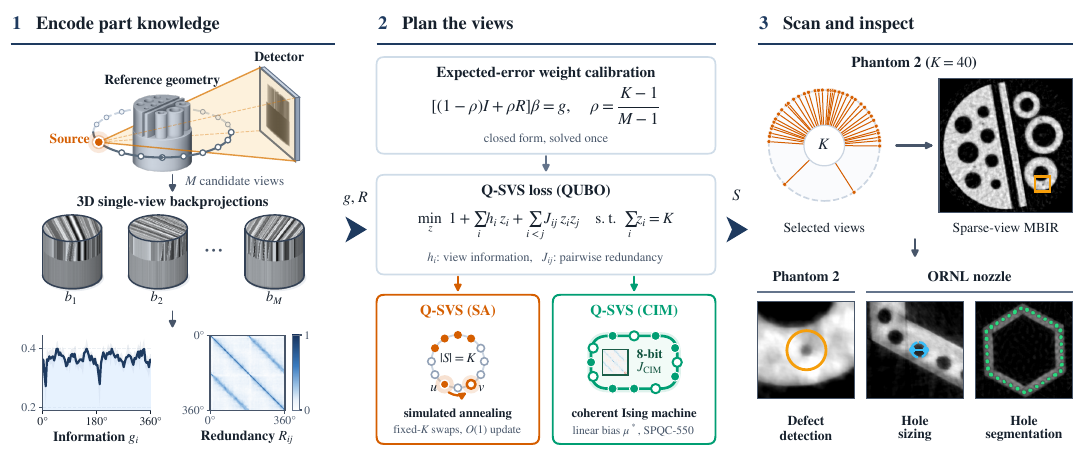}
  \caption{Overview of Q-SVS. Stage 1 computes the single-view backprojection $b_i$ of each candidate view from the reference geometry to obtain the information vector $g$ and redundancy matrix $R$; this step is performed once per part type. Stage 2 solves for the view weights under a given view budget $K$ to construct the Q-SVS loss, which is then minimized by classical simulated annealing, Q-SVS (SA), or a coherent Ising machine, Q-SVS (CIM). Stage 3 scans the part at the selected views $S$, reconstructs the volume, and performs downstream inspection.}
  \label{fig:framework}
\end{figure*}

Q-SVS selects sparse views for industrial cone-beam CT through two core components: a QUBO formulation of sparse-view selection (Section~3.1) and penalty-free solvers that respect the fixed view budget (Section~3.2), as illustrated in Fig.~\ref{fig:framework}. Given a defect-free CAD model or standard reference volume, Q-SVS constructs single-view backprojection basis atoms and derives the Q-SVS loss by jointly capturing single-view information and pairwise redundancy. For classical and optical quantum hardware, we design the cardinality-preserving swap annealing solver Q-SVS (SA) and the penalty-free hardware mapping Q-SVS (CIM), respectively. After view selection, the CT system acquires projections only at the $K$ selected views and reconstructs the volume using standard three-dimensional model-based iterative reconstruction (MBIR).

\subsection{QUBO-Based Sparse-View Selection Formulation}

\textbf{Single-view backprojection basis atoms and prior statistics.} In industrial nondestructive testing, a defect-free CAD model or standard reference volume of the part is generally available before inspection. Vectorizing this reference volume on the valid voxel grid and applying unit $\ell_2$ normalization yields the reference vector $x_{\mathrm{ref}} \in \mathbb{R}^n$, where $\|x_{\mathrm{ref}}\|_2 = 1$. For $M$ candidate cone-beam views, $x_{\mathrm{ref}}$ is forward-projected, ramp-filtered, and backprojected into three dimensions on the same grid for each candidate view $i \in \{1, \dots, M\}$. Normalizing each resulting image to unit $\ell_2$ norm produces the single-view backprojection basis atom $b_i \in \mathbb{R}^n$ with $\|b_i\|_2 = 1$, which represents the structural information contributed by view $i$ alone.

From $x_{\mathrm{ref}}$ and the full set of basis atoms $\{b_i\}_{i=1}^M$, two prior quantities with direct physical interpretations are computed in advance. The single-view information vector $g \in \mathbb{R}^M$ has components $g_i = b_i^\top x_{\mathrm{ref}}$ that measure how well view $i$ individually matches the reference structure. The inter-view correlation matrix $R \in \mathbb{R}^{M \times M}$ has entries $R_{ij} = b_i^\top b_j$ that measure the information overlap, or redundancy, between views $i$ and $j$. By the properties of inner products, $R$ is symmetric positive semidefinite because $v^\top R v = \|\sum_{i=1}^M v_i b_i\|_2^2 \ge 0$ for every $v \in \mathbb{R}^M$, and unit normalization ensures $R_{ii} = b_i^\top b_i = 1$ on the diagonal.

\textbf{Quadratic expansion of reconstruction error.} Let $K$ ($1 \le K < M$) denote the sparse view budget, and let $z \in \{0, 1\}^M$ be a binary selection vector where $z_i = 1$ indicates that view $i$ is selected and $z_i = 0$ otherwise. The selected subset is $S = \{i : z_i = 1\}$, subject to the cardinality constraint $\sum_{i=1}^M z_i = K$. Under linear reconstruction fidelity, a well-chosen subset yields a weighted combination of its basis atoms that closely approximates $x_{\mathrm{ref}}$. Assigning each candidate view $i$ a subset-independent weight $\beta_i \in \mathbb{R}$ collected into $\beta \in \mathbb{R}^M$, the weighted reconstruction is $\sum_{i=1}^M z_i \beta_i b_i$, and its squared reconstruction error relative to $x_{\mathrm{ref}}$ is
\begin{equation}
  E(z; \beta) = \left\| x_{\mathrm{ref}} - \sum_{i=1}^M z_i \beta_i b_i \right\|_2^2.
  \label{eq:recon_err}
\end{equation}
Expanding the squared $\ell_2$ norm in Eq.~(\ref{eq:recon_err}) by inner products gives
\begin{equation}
{\medmuskip=1.5mu \thickmuskip=2.4mu
\begin{aligned}
  E(z; \beta) &= \Bigl(x_{\mathrm{ref}} - \sum_{i=1}^M z_i \beta_i b_i\Bigr)^{\!\top}\!\Bigl(x_{\mathrm{ref}} - \sum_{j=1}^M z_j \beta_j b_j\Bigr) \\
  &= \|x_{\mathrm{ref}}\|_2^2 - 2\!\sum_{i=1}^M z_i \beta_i (b_i^{\!\top}\!x_{\mathrm{ref}}) + \sum_{i=1}^M\mkern-4mu\sum_{j=1}^M z_i z_j \beta_i \beta_j (b_i^{\!\top}\!b_j).
\end{aligned}}
  \label{eq:expand}
\end{equation}
Substituting $\|x_{\mathrm{ref}}\|_2^2 = 1$, $b_i^\top x_{\mathrm{ref}} = g_i$, and $b_i^\top b_j = R_{ij}$ into Eq.~(\ref{eq:expand}) and separating diagonal terms ($i = j$) from off-diagonal terms ($i \neq j$) yields
\begin{equation}
\begin{aligned}
  E(z; \beta) &= 1 - 2\sum_{i=1}^M \beta_i g_i z_i + \sum_{i=1}^M \beta_i^2 R_{ii} z_i^2 \\
  &\quad + \sum_{i=1}^M \sum_{j \neq i} \beta_i \beta_j R_{ij} z_i z_j.
\end{aligned}
  \label{eq:split}
\end{equation}
Since binary variables satisfy $z_i^2 = z_i$ and $R_{ii} = 1$, the diagonal quadratic term merges into the linear term:
\begin{equation}
  E(z; \beta) = 1 + \sum_{i=1}^M (\beta_i^2 - 2\beta_i g_i) z_i + \sum_{i=1}^M\!\sum_{j \neq i} \beta_i \beta_j R_{ij} z_i z_j.
  \label{eq:quad_raw}
\end{equation}
Equation~(\ref{eq:quad_raw}) cleanly separates the two mechanisms of sparse-view selection: the linear term captures the net information gain of an individual view, while the quadratic term penalizes selecting two strongly correlated views ($R_{ij} > 0$) simultaneously, thereby suppressing redundancy.

Proper calibration of the weight vector $\beta$ is essential for Eq.~(\ref{eq:quad_raw}) to remain accurate. If weights are chosen in isolation without accounting for inter-view overlap, such as simply scaling by $g_i$, the $K$ linear terms and $K(K-1)$ quadratic terms lose scale balance as $K$ varies, severely distorting the objective. Conversely, assigning a single uniform weight $\bar{\beta}$ to all views fails to adapt to the directional anisotropy of industrial parts.

\textbf{Weight calibration via conditional expectation.} To calibrate $\beta$ in one shot without knowing the optimal subset $S$, we model $z$ as a random vector uniformly distributed over all $\binom{M}{K}$ valid $K$-view subsets and minimize the expected reconstruction error $\mathbb{E}_z[E(z; \beta)]$. Under uniform sampling of $K$ views from $M$ candidates, any single view is selected with probability $K/M$. Conditioned on view $i$ being selected, $K-1$ views are drawn uniformly from the remaining $M-1$ candidates, so any other view $j \neq i$ is selected simultaneously with conditional probability $\rho = (K-1)/(M-1)$. Thus,
\begin{equation}
  \mathbb{E}[z_i] = \frac{K}{M}, \quad \mathbb{E}[z_i z_j] = \frac{K}{M}\rho \ (i \neq j), \quad \rho = \frac{K - 1}{M - 1}.
  \label{eq:prob}
\end{equation}
Substituting Eq.~(\ref{eq:prob}) into Eq.~(\ref{eq:quad_raw}) and taking the expectation term by term yields
\begin{equation}
{\medmuskip=1.5mu \thickmuskip=2.4mu
\begin{aligned}
  \mathbb{E}_z[E(z; \beta)] &= 1 + \sum_{i=1}^M (\beta_i^2 - 2\beta_i g_i)\mathbb{E}[z_i] + \sum_{i \neq j} \beta_i \beta_j R_{ij}\mathbb{E}[z_i z_j] \\
  &= 1 + \frac{K}{M}\Bigl(\sum_{i=1}^M \beta_i^2 - 2\sum_{i=1}^M \beta_i g_i + \rho \sum_{i \neq j} \beta_i \beta_j R_{ij}\Bigr).
\end{aligned}}
  \label{eq:exp_expand}
\end{equation}
Using $R_{ii} = 1$, we split each diagonal square as $\beta_i^2 = (1-\rho)\beta_i^2 + \rho R_{ii}\beta_i^2$. Combining $\rho \sum_{i=1}^M R_{ii}\beta_i^2$ with the off-diagonal sum forms the complete quadratic form $\rho\,\beta^\top R \beta$, simplifying Eq.~(\ref{eq:exp_expand}) to
\begin{equation}
  \mathbb{E}_z[E(z; \beta)] = 1 + \frac{K}{M}\Big(\beta^\top \big((1-\rho)I + \rho R\big)\beta - 2 g^\top \beta\Big),
  \label{eq:exp_mat}
\end{equation}
where $I \in \mathbb{R}^{M \times M}$ is the identity matrix. For every sparse budget $1 \le K < M$, we have $0 \le \rho < 1$, so $1 - \rho > 0$. Since $R$ is symmetric positive semidefinite, every nonzero vector $v \in \mathbb{R}^M$ satisfies
\[
  v^\top \big((1-\rho)I + \rho R\big)v = (1-\rho)\|v\|_2^2 + \rho \left\|\sum_{i=1}^M v_i b_i\right\|_2^2 > 0.
\]
Hence $(1-\rho)I + \rho R$ is strictly symmetric positive definite, and $\mathbb{E}_z[E(z; \beta)]$ is strictly convex in $\beta$ with a unique global minimizer. Setting the gradient of Eq.~(\ref{eq:exp_mat}) with respect to $\beta$ to zero and dropping the positive factor $2K/M$ gives the closed-form calibration equation:
\begin{equation}
\begin{aligned}
  \nabla_\beta \mathbb{E}_z[E(z;\beta)] &= \frac{2K}{M}\Big(\big((1-\rho)I + \rho R\big)\beta - g\Big) = 0 \\
  &\Longrightarrow \big((1-\rho)I + \rho R\big)\beta = g.
\end{aligned}
  \label{eq:calib}
\end{equation}
Writing row $i$ of Eq.~(\ref{eq:calib}) as $\beta_i + \rho \sum_{j \neq i} R_{ij}\beta_j = g_i$ reveals its physical meaning: the self-contribution $\beta_i$ of view $i$ plus the expected overlapping contribution $\rho \sum_{j \neq i} R_{ij}\beta_j$ from all other views equals the single-view information $g_i$. When $K = 1$, $\rho = 0$ and Eq.~(\ref{eq:calib}) reduces to the optimal single-view projection weight $\beta_i = g_i$. As $K$ increases, $\rho$ grows proportionally, automatically attenuating weights along densely redundant directions while preserving higher weights along informative directions tangent to thin walls or micro-holes. This single linear system achieves both per-view geometric adaptation and scale balance between linear and quadratic terms.

\textbf{Q-SVS loss function.} Substituting the calibrated weights $\beta$ from Eq.~(\ref{eq:calib}) back into Eq.~(\ref{eq:quad_raw}) and merging symmetric pairs $\{i, j\}$ ($i < j$) defines the linear coefficients $h_i$ and quadratic couplings $J_{ij}$:
\begin{equation}
  h_i = \beta_i^2 - 2\beta_i g_i, \quad J_{ij} = 2\beta_i\beta_j R_{ij}\ (i \neq j), \quad J_{ii} = 0.
  \label{eq:hJ}
\end{equation}
Without further approximation, sparse-view selection takes the explicit QUBO form termed the Q-SVS loss:
\begin{equation}
  \min_{\substack{z \in \{0,1\}^M \\ \sum_{i=1}^M z_i = K}} E(z) = 1 + \sum_{i=1}^M h_i z_i + \sum_{1 \le i < j \le M} J_{ij} z_i z_j.
  \label{eq:qubo}
\end{equation}
In Eq.~(\ref{eq:qubo}), $h_i$ represents the net error reduction from adding view $i$ alone, where more negative values indicate higher single-view utility, while $J_{ij}$ captures pairwise interaction, discouraging similar views from clustering when $J_{ij} > 0$ and favoring complementary views when $J_{ij} < 0$.

\textbf{Theoretical property.} Derived directly from reconstruction error, the Q-SVS loss also satisfies a useful upper-bound property. For any subset $S$, let $w_S^*$ be the optimal weights refitted specifically for $S$, yielding the minimum achievable error $E_{\min}(S) = \min_w \|x_{\mathrm{ref}} - B_S w\|_2^2 = 1 - g_S^\top R_S^{-1} g_S$, where $B_S$ collects the selected basis atoms and $g_S$ and $R_S$ are the corresponding subblocks of $g$ and $R$. The difference between the Q-SVS loss and this minimum error satisfies
\begin{equation}
  E(S; \beta) - E_{\min}(S) = \big\|B_S(\beta_S - w_S^*)\big\|_2^2 \ge 0.
  \label{eq:upper_bound}
\end{equation}
Thus, the Q-SVS loss never underestimates the optimal error of a view subset: reducing $E(S; \beta)$ guarantees that $E_{\min}(S)$ lies at or below the same level. Because $E_{\min}(S)$ does not depend on $\beta$, solving Eq.~(\ref{eq:calib}) simultaneously minimizes the expected gap between $E(S; \beta)$ and $E_{\min}(S)$ over all $K$-view subsets. As a result, a single weight calibration suffices to evaluate any subset accurately using simple additions and subtractions. Note that $E_{\min}(S)$ in Eq.~(\ref{eq:upper_bound}) is precisely the VCL used in VCLS~\cite{lin2026vcls}; Section~4.4 verifies this upper-bound relation experimentally.

\textbf{Comparison with subset-coupled selection methods.} Unlike subset-coupled selection methods such as VCLS, which refit a $K \times K$ linear system on every candidate evaluation at $O(K^2)$--$O(K^3)$ cost and cannot be expressed as an explicit quadratic objective because of nested matrix inversions, Eq.~(\ref{eq:calib}) decouples weight calibration from discrete view selection once and for all. The resulting explicit quadratic model supports both high-speed classical annealing and direct execution on optical quantum hardware.

\subsection{Penalty-Free Solving with Fixed View Count}

The main challenge in minimizing Eq.~(\ref{eq:qubo}) is enforcing the cardinality constraint $\sum_{i=1}^M z_i = K$. The standard method adds a quadratic penalty $\lambda(\sum_{i=1}^M z_i - K)^2$ to the objective, which adds $+2\lambda z_i z_j$ uniformly to every pair of views. This approach suffers on both classical and physical platforms. In single-bit-flip classical annealing, $\lambda$ is hard to tune: small values violate the budget $K$, whereas large values create steep energy barriers between feasible states that obscure the true couplings $J_{ij}$ and degrade convergence. On physical Ising machines with finite quantization precision, large $+2\lambda$ offsets consume most of the coupling dynamic range and mask the actual inter-view couplings.

We therefore avoid quadratic penalties and design two dedicated solvers matched to the execution physics of classical processors and CIMs.

\subsubsection{Cardinality-Preserving Swap Annealing: Q-SVS (SA)}

On classical processors, Q-SVS (SA) uses the explicit quadratic structure of Eq.~(\ref{eq:qubo}) to perform SA directly over feasible subsets with $|S| = K$, requiring no penalty parameter.

\textbf{View swaps and $O(1)$ incremental evaluation.} The search preserves $|S| = K$ at every step by replacing one selected view $u \in S$ with one unselected view $v \notin S$, forming the candidate subset $S' = (S \setminus \{u\}) \cup \{v\}$. For every candidate view $i \in \{1, \dots, M\}$, the solver maintains its local field relative to the current subset $S$:
\begin{equation}
  f_i = h_i + \sum_{j \in S} J_{ij}.
  \label{eq:local_field}
\end{equation}
The exact energy change $\Delta E(u \to v) = E(S') - E(S)$ follows in two steps. Removing $u$ from $S$ eliminates $h_u$ and all couplings between $u$ and the remaining selected views, changing the energy by $-f_u$ since $J_{uu} = 0$. Inserting $v$ into $S \setminus \{u\}$ adds $h_v + \sum_{j \in S \setminus \{u\}} J_{vj} = f_v - J_{vu}$. By symmetry ($J_{vu} = J_{uv}$), the exact incremental energy change is
\begin{equation}
  \Delta E(u \to v) = f_v - f_u - J_{uv}.
  \label{eq:deltaE}
\end{equation}
Evaluating any trial swap takes $O(1)$ scalar operations, completely independent of the view budget $K$. Only when a swap is accepted does the solver perform an $O(M)$ vector update $f_i \leftarrow f_i - J_{iu} + J_{iv}$. Compared with subset-coupled methods that update a $K \times K$ matrix inverse on every trial, the per-trial cost is substantially smaller.

\textbf{Global optimization via SA.} Rather than greedy descent that stops at the first local minimum, Q-SVS (SA) follows an exponential cooling schedule $T_t$ and accepts trial swaps according to the Metropolis criterion with probability $\min(1, \exp(-\Delta E / T_t))$~\cite{kirkpatrick1983}. High temperatures allow the search to cross energy barriers for global exploration, while low temperatures guide convergence toward low-energy states. Running multiple independent chains in parallel and applying a deterministic terminal 1-swap local optimality check further improves solution stability.

Sequential swaps inherently maintain cardinality on a classical CPU without penalties. In contrast, a CIM evolves all optical pulses in parallel and cannot execute sequential swaps, requiring a different mechanism to control the view count.

\subsubsection{Penalty-Free Mapping to a Coherent Ising Machine: \mbox{Q-SVS} (CIM)}

A CIM encodes binary variables in optical pulses taking values in $\{-1, +1\}$, referred to as spins. The pulses interact simultaneously inside an optical loop and settle into a low-energy configuration within milliseconds, from which a candidate solution is read out. Because this hardware natively minimizes pairwise quadratic models, it directly accommodates the Q-SVS loss. The QBoson SPQC-550 used in this work provides 550 spins with 8-bit integer coupling coefficients. Solving Eq.~(\ref{eq:qubo}) on this device requires addressing three practical issues: controlling the selected view count, encoding linear terms, and handling candidate sets larger than the hardware spin capacity.

\textbf{Controlling view count with a linear bias.} To control the view count without inflating every coupling by $2\lambda$ and exhausting the 8-bit hardware range, we shift all linear coefficients by a common bias $\mu^*$:
\begin{equation}
  h_i \leftarrow h_i + \mu^*.
  \label{eq:mu_shift}
\end{equation}
A larger $\mu^*$ increases the cost of selecting each view and reduces the total number of selected views, acting as a cardinality control knob. Rather than tuning $\mu^*$ manually, we obtain it directly from a continuous relaxation. For a batch of $N$ candidate views sent to hardware, let $H_{ii} = \beta_i^2$ and $H_{ij} = J_{ij}/2$. Relaxing the binary variables to the continuous interval $[0, 1]$ turns Eq.~(\ref{eq:qubo}) into a convex quadratic program:
\begin{equation}
  \min_{\substack{z \in [0, 1]^N \\ \sum_{i=1}^N z_i = K}} \left( z^\top H z - 2\sum_{i=1}^N \beta_i g_i z_i \right).
  \label{eq:qp}
\end{equation}
This convex program can be solved rapidly on a CPU, and the Lagrange multiplier associated with $\sum_{i=1}^N z_i = K$ yields $\mu^*$ directly. Applying Eq.~(\ref{eq:mu_shift}) concentrates hardware outputs near $K$ selected views while leaving the pairwise couplings unaltered. To make full use of the 8-bit quantization range, a uniform constant is subtracted from all pairwise couplings before solving Eq.~(\ref{eq:qp}) for $\mu^*$. Because every feasible $K$-view subset contains the same number of view pairs, this constant shift preserves the relative ranking of all feasible subsets while balancing the distribution of coupling values, and the resulting $\mu^*$ automatically accounts for the shift.

\textbf{Encoding linear terms as couplings.} Because the hardware operates on $\pm 1$ spins and accepts only pairwise couplings without a separate linear-field interface, we map $z_i = (1 + s_i)/2$, where $s_i = +1$ denotes selection and $s_i = -1$ denotes omission. Under this transformation, the pairwise view couplings become $J_{ij}/4$ and the effective linear coefficient of view $i$ becomes $\eta_i = \frac{1}{2} h_i + \frac{1}{4}\sum_{j \neq i} J_{ij}$, with $h_i$ already shifted by Eq.~(\ref{eq:mu_shift}). To represent $\eta_i s_i$ through pairwise couplings, we introduce $r$ auxiliary variables called reference spins that are locked to take the same sign. Using only a single reference spin would produce disproportionately large couplings between the reference spin and the view spins, causing small inter-view couplings to vanish under uniform 8-bit quantization. Splitting $\eta_i$ evenly across $r$ reference spins reduces each view-to-reference coupling by a factor of $r$ and preserves quantization fidelity. Ferromagnetic couplings of strength $\gamma_{\mathrm{lock}} > 0$ are placed among the reference spins to lock their signs together. The resulting hardware Hamiltonian is
\begin{equation}
\begin{aligned}
  \mathcal{H}(s) &= \sum_{1 \le i < j \le N} \frac{J_{ij}}{4}\, s_i s_j + \sum_{i=1}^N \sum_{t=1}^r \frac{\eta_i}{r}\, s_i s_{N+t} \\
  &\quad - \gamma_{\mathrm{lock}} \sum_{(t, t') \in \mathcal{E}_{\mathrm{ref}}} s_{N+t} s_{N+t'},
\end{aligned}
  \label{eq:cim_ham}
\end{equation}
where $\mathcal{E}_{\mathrm{ref}}$ denotes the set of connections among reference spins. After optical evolution, denoting the consensus sign of the reference spins by $s_{\mathrm{ref}}$, we decode the selected views via $z_i = (1 + s_i s_{\mathrm{ref}})/2$.

\textbf{Batched solving.} Since the device handles at most 550 spins at once, larger candidate pools are solved in batches. Each batch combines the current best $K$ views with a subset of unexamined candidate views and keeps the lower-energy solution under Eq.~(\ref{eq:qubo}) until every candidate view has been evaluated. If a hardware sample differs from $K$ by a few views, views are added or dropped greedily according to the local field in Eq.~(\ref{eq:local_field}) until the cardinality reaches $K$ exactly. Batching is solely a consequence of current hardware capacity; once hardware accommodates all candidates simultaneously, a single optical evolution suffices.

\section{Experiments and Analysis}

\subsection{Experimental Setup}

\begin{figure}[t]
  \centering
  \includegraphics[width=0.78\columnwidth]{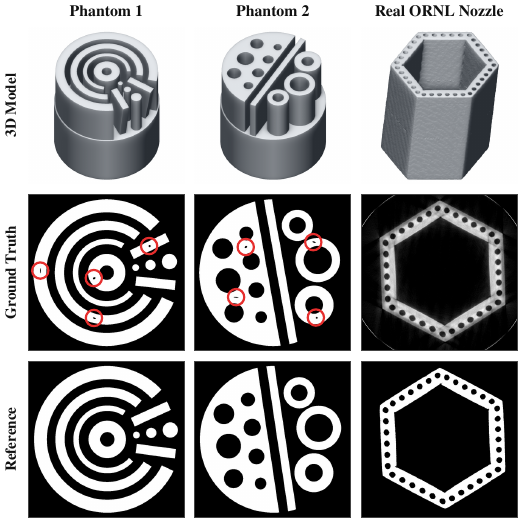}
  \caption{Test objects. The top row shows three-dimensional models, the middle row shows ground-truth slices, and the bottom row shows the reference geometries used for view selection. Red circles mark micro-cavity defects on the displayed slices. The reference geometries of the simulated phantoms exclude these defects and include a $1.5^\circ$ rotation and a small translation relative to the ground truth. The ground truth for the nozzle is the 1050-view reconstruction.}
  \label{fig:phantoms}
\end{figure}

\begin{table*}[t]
  \centering
  \caption{Three-dimensional MBIR normalized root-mean-square error (NRMSE, lower is better). VCLS and Q-SVS (SA) report the mean over 5 seeds; Uniform, DEIM, and QR-Manohar are deterministic; Q-SVS (CIM) reports the lowest-loss sample from a single hardware job. Best values in each column are in bold, and second-best values are underlined.}
  \label{tab:main_nrmse}
  \footnotesize
  \setlength{\tabcolsep}{4.8pt}
  \begin{tabular}{@{}l cccc cccc cccc@{}}
    \toprule
    & \multicolumn{4}{c}{Phantom 1} & \multicolumn{4}{c}{Phantom 2} & \multicolumn{4}{c}{Real Nozzle} \\
    \cmidrule(lr){2-5}\cmidrule(lr){6-9}\cmidrule(lr){10-13}
    Method & $K{=}40$ & $K{=}80$ & $K{=}120$ & Mean & $K{=}40$ & $K{=}80$ & $K{=}120$ & Mean & $K{=}40$ & $K{=}80$ & $K{=}120$ & Mean \\
    \midrule
    Uniform & 0.1574 & 0.1165 & 0.1025 & 0.1255 & 0.1511 & 0.1140 & 0.1000 & 0.1217 & 0.2632 & 0.1898 & 0.1335 & 0.1955 \\
    DEIM & 0.1768 & 0.1212 & 0.1072 & 0.1351 & 0.1526 & 0.1150 & 0.1006 & 0.1227 & 0.2500 & 0.1737 & 0.1425 & 0.1887 \\
    QR-Manohar & 0.1675 & 0.1219 & 0.1077 & 0.1324 & 0.1508 & 0.1151 & 0.1007 & 0.1222 & 0.2436 & 0.1841 & 0.1495 & 0.1924 \\
    VCLS & \underline{0.1484} & \textbf{0.1158} & \underline{0.1006} & \underline{0.1216} & 0.1428 & \underline{0.1098} & 0.0972 & 0.1166 & \underline{0.2218} & 0.1492 & 0.1295 & 0.1669 \\
    \midrule
    Q-SVS (SA) & \textbf{0.1462} & \underline{0.1161} & 0.1007 & \textbf{0.1210} & \textbf{0.1391} & \textbf{0.1095} & \underline{0.0971} & \textbf{0.1152} & \textbf{0.2199} & \underline{0.1471} & \textbf{0.1252} & \textbf{0.1641} \\
    Q-SVS (CIM) & 0.1499 & 0.1171 & \textbf{0.1003} & 0.1225 & \underline{0.1401} & \textbf{0.1095} & \textbf{0.0970} & \underline{0.1155} & 0.2247 & \textbf{0.1443} & \underline{0.1264} & \underline{0.1651} \\
    \bottomrule
  \end{tabular}
\end{table*}

\begin{figure*}[t]
  \centering
  \includegraphics[width=\textwidth]{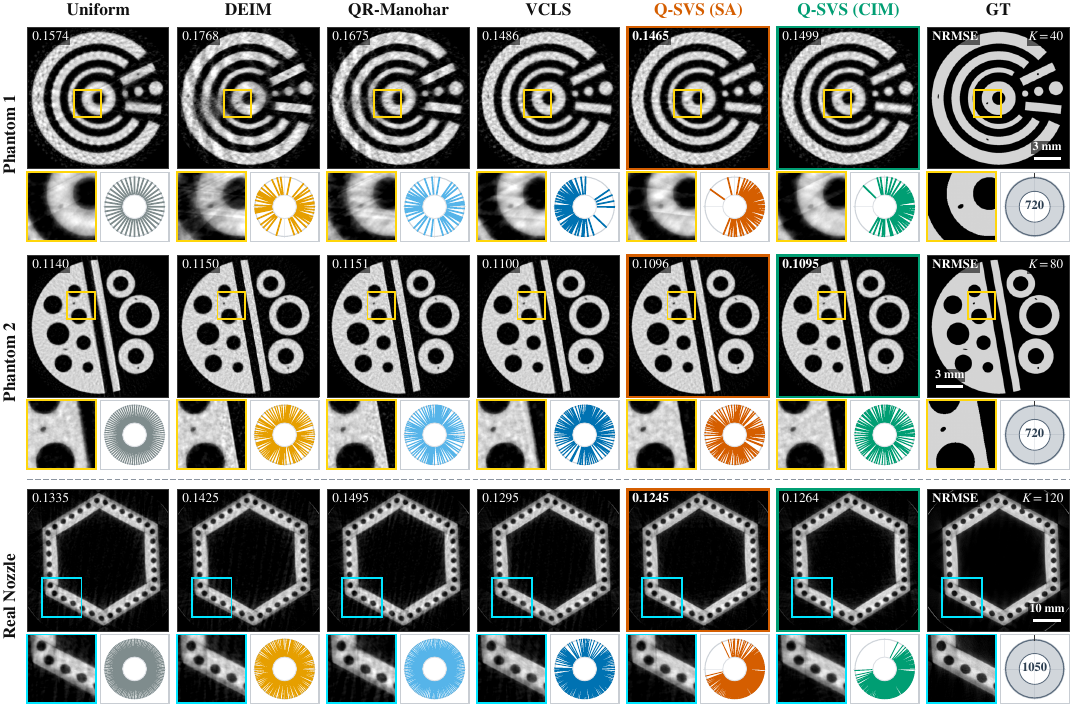}
  \caption{Reconstructed slices and selected view distributions. Top-left numbers indicate NRMSE ($\downarrow$), with the lowest value in each row in bold. Yellow and cyan boxes show zoomed regions, and gray insets display the polar view distributions. VCLS and Q-SVS (SA) show the run with median NRMSE out of 5 runs.}
  \label{fig:main_visual}
\end{figure*}

\textbf{Test objects.} The experiments evaluate two simulated industrial phantoms and one real metallic fuel nozzle (Fig.~\ref{fig:phantoms}). Phantom~1 consists of concentric split rings, slanted struts, and thin cylinders, while Phantom~2 contains a perforated half-cylinder, angled baffles, and sleeves. Both phantoms measure $\varnothing 15 \times 15~\text{mm}$, are reconstructed on a $1000^3$ voxel grid (voxel size 0.017~mm), and each contains eight randomly placed enclosed micro-cavities as target defects. The real test object is an additively manufactured metallic fuel nozzle from the public Oak Ridge National Laboratory (ORNL) dataset~\cite{ornl2025}, featuring 36 cooling holes distributed around a hexagonal wall with a reference mean hole diameter of 1.93~mm.

\textbf{Scanning geometry.} For the simulated scans, $M = 720$ candidate cone-beam views are spaced uniformly over $360^\circ$ with a $1000^2$ detector (pixel pitch 0.127~mm), source-to-detector distance 808.8~mm, and source-to-object distance 110.0~mm; projections include polychromatic beam hardening and Poisson noise. The nozzle dataset contains $M = 1050$ measured cone-beam views acquired on a $1024^2$ detector (pixel pitch 0.200~mm) with source-to-detector distance 808.5~mm and source-to-object distance 243.3~mm, reconstructed on a $1024^3$ voxel grid (voxel size 0.0602~mm).

\textbf{Reference geometry.} For the simulated phantoms, the reference geometry is the defect-free CAD model, so defect locations remain unseen during view selection. To reflect realistic fixture misalignment between the reference model and inspected parts, we apply a $1.5^\circ$ rotation and a $(+0.06, -0.04, 0)~\text{mm}$ translation to the reference geometry. Because the public ORNL dataset contains only a single scanned nozzle and provides no CAD model, the nozzle follows the official VCLS repository~\cite{mbirjax_apps} by using its binary reference volume obtained from three-class Otsu thresholding of the full-view reconstruction, retaining only the macroscopic nominal contour; all prior-based methods share this identical reference volume for fair comparison.

\textbf{Compared methods.} We compare Q-SVS against four baselines: uniform sampling, DEIM~\cite{chaturantabut2010}, column-pivoted QR factorization (QR-Manohar)~\cite{manohar2018}, and VCLS~\cite{lin2026vcls}, where the first three are deterministic. VCLS initializes from uniform views with parameters $r_1 = 0.001$ and $r_2 = 0.1$. For each random seed, Q-SVS (SA) runs 8 annealing chains of 750 sweeps each, selects the lowest-energy solution, and performs a terminal 1-swap optimality check. Q-SVS (CIM) runs on a 550-spin QBoson SPQC-550 device. On the nozzle, 3--4 batches cover all candidates ($r = 140$ with 405 candidate views per batch for $K \le 160$, and $r = 64$ with 480 candidate views per batch for $K = 200$); each batch returns 10 samples, from which the lowest Q-SVS loss solution is chosen, with only cardinality add/drop repair and no subsequent local search. VCLS and Q-SVS (SA) share the same 5 random seeds (100--104), with VCLS running once per seed as in its public implementation. Unless stated otherwise, both report the 5-run mean, and visual comparisons display the run with median metric value.

\begin{figure*}[t]
  \centering
  \includegraphics[width=\textwidth]{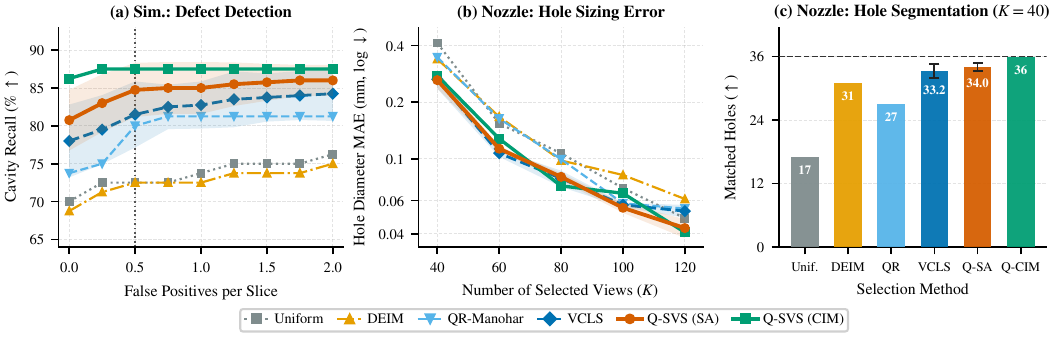}
  \caption{Quantitative downstream inspection results. (a) Aggregate FROC curves across all 16 micro-cavities in the two phantoms over five budgets ($K = 40$--$120$), with the vertical dashed line marking 0.5 false positives per slice. (b) Mean absolute diameter error across the 36 cooling holes of the nozzle. (c) Number of matched cooling holes at $K = 40$, with the dashed line marking all 36 holes. Shaded bands and error bars represent $\pm 1$ standard deviation over 5 runs.}
  \label{fig:downstream_ndt}
\end{figure*}

\textbf{Reconstruction and evaluation.} After view selection, all methods share the same three-dimensional MBIR pipeline in MBIRJAX~\cite{mbirjax2024} using 15 iterations. Reconstruction accuracy is evaluated by normalized root-mean-square error (NRMSE), defined as $\mathrm{NRMSE} = \|\hat{x} - x\|_2 / \|x\|_2$, where $\hat{x}$ is the sparse-view reconstruction and $x$ is the ground truth; NRMSE is computed over the full object for the simulated phantoms and over the hexagonal nozzle body relative to the 1050-view reconstruction for the real nozzle. Three downstream inspection tasks are evaluated. For defect detection, dark spot candidates inside the part are extracted with a morphological black-hat transform, ranked by peak intensity drop, and matched one-to-one against ground-truth cavities (counting a hit when pixel overlap occurs or centroid distance is at most 15 pixels); cavity recall across false-positive rates is evaluated with free-response receiver operating characteristic (FROC) curves. For hole sizing, the mean absolute error (MAE) of fitted diameters across all 36 cooling holes is measured against the full-view reference. For hole segmentation, a unified adaptive threshold extracts hole regions that are matched one-to-one with reference holes, counting matches with intersection over union ($\mathrm{IoU} \ge 0.5$) as correct. The primary reconstruction comparison uses $K \in \{40, 80, 120\}$, downstream inspection and loss validation include $K = 60$ and $100$, and runtime scaling extends to $K = 200$. Runtime measures view selection only: classical solvers run on a single Intel Xeon Gold 6530 CPU core (reporting the median across runs), while CIM runtime sums the optical evolution times across batches. Three-dimensional reconstruction runs on a single RTX 6000D GPU.

\subsection{Reconstruction Accuracy}

\begin{figure}[t]
  \centering
  \includegraphics[width=0.88\columnwidth]{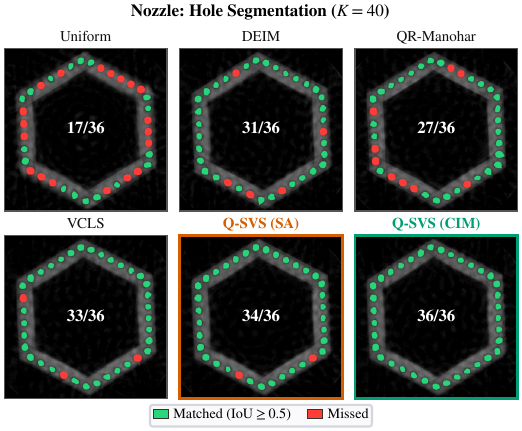}
  \caption{Spatial visualization of automated hole segmentation on the nozzle at $K = 40$. Green denotes correctly matched holes ($\mathrm{IoU} \ge 0.5$), red denotes missed holes, and central numbers indicate the count of matched holes.}
  \label{fig:nozzle_seg}
\end{figure}

Table~\ref{tab:main_nrmse} lists the reconstruction errors of all methods across the three objects and three view budgets. Q-SVS (SA) outperforms all three deterministic baselines in every setting and achieves lower error than VCLS in seven of the nine cases. Its three-budget mean error is the lowest on all three objects, reducing error by 0.5\%, 1.2\%, and 1.7\% relative to VCLS. The largest gain occurs on the nozzle at $K = 120$, where NRMSE drops from 0.1295 to 0.1252, a reduction of 3.3\% (Welch's $t$-test, $p \approx 0.017$). Achieving lower mean error than VCLS while solving for the view weights only once confirms that the derived QUBO loss accurately tracks reconstruction error.

Physical hardware execution matches this accuracy. Q-SVS (CIM) achieves three-budget mean errors of 0.1225, 0.1155, and 0.1651, staying within 1.3\% of the classical solver on every object, and achieves the lowest error among all methods on Phantom~1 at $K = 120$, Phantom~2 at $K = 80$ and $120$, and the nozzle at $K = 80$.

Figure~\ref{fig:main_visual} compares the reconstructed slices visually. Under sparse sampling, uniform sampling and both subspace baselines leave prominent streak artifacts, especially inside the rings and around the micro-cavities of Phantom~1. In contrast, VCLS and both Q-SVS solvers preserve sharper edges and make the micro-cavities much easier to identify.

The polar view distributions in the bottom-right insets of Fig.~\ref{fig:main_visual} further reveal how the methods differ. On the nozzle at $K = 120$, the shortest arc containing 90\% of the selected views spans $321^\circ$ for uniform sampling and $297^\circ$ for VCLS, but narrows to $215^\circ$ for Q-SVS (SA) and $181^\circ$ for Q-SVS (CIM). Phantom~1 at $K = 40$ exhibits the same trend, shrinking from $229^\circ$ under VCLS to $172^\circ$ under Q-SVS (SA). Along a circular trajectory, opposing views traverse nearly identical ray paths and carry highly redundant information, which is the same physical principle behind short-scan reconstruction covering $180^\circ$ plus the fan angle~\cite{parker1982}.
\begin{figure*}[t]
  \centering
  \includegraphics[width=\textwidth]{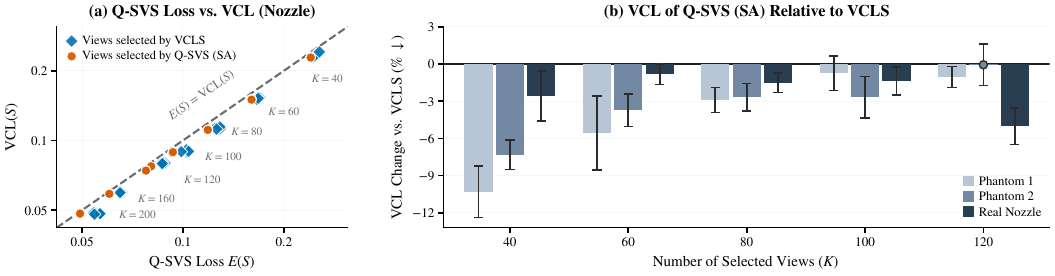}
  \caption{Validation of the Q-SVS loss. (a) Comparison between $E(S)$ and $\mathrm{VCL}(S)$ across 70 nozzle view subsets spanning seven budgets ($K = 40$--$200$), with the dashed line marking $E(S) = \mathrm{VCL}(S)$. (b) Relative change in VCL of subsets selected by Q-SVS (SA) compared with VCLS, where bars show 5-run means, error bars show $\pm 1$ standard deviation, and dots mark near-zero means.}
  \label{fig:surrogate_vcl}
\end{figure*}
\begin{figure*}[t]
  \centering
  \includegraphics[width=\textwidth]{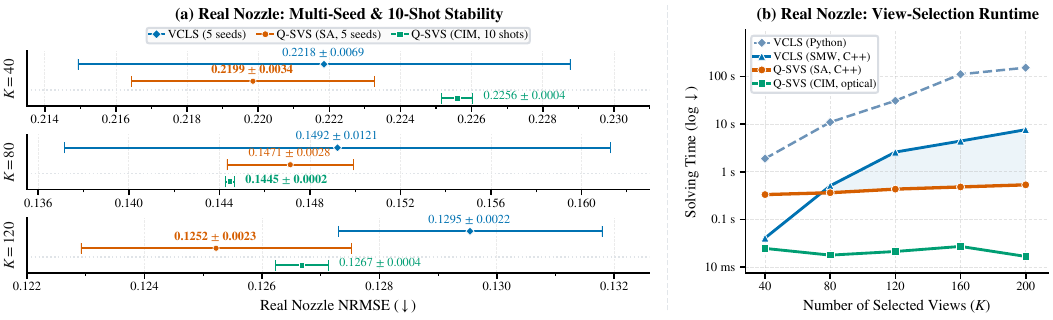}
  \caption{Multi-run stability and selection runtime on the nozzle. (a) Multi-run NRMSE showing mean $\pm 1$ standard deviation across 5 independent random seeds for VCLS and Q-SVS (SA), and across 10 samples from a single hardware job for Q-SVS (CIM). (b) View selection runtime, with classical methods run on a single CPU core and Q-SVS (CIM) reporting the summed optical evolution time across batches.}
  \label{fig:stab_runtime}
\end{figure*}
Because the quadratic coupling in Q-SVS directly penalizes this overlap, it avoids redundant opposing pairs: on the nozzle at $K = 120$, 89\% of VCLS views have a near-opposing partner within $2^\circ$, compared with 48\% for Q-SVS (SA). On Phantom~2, where holes and sleeves are oriented across all directions, all methods distribute views more broadly, with 90\%-coverage arcs exceeding $290^\circ$.

\subsection{Downstream Inspection}

While NRMSE measures global fidelity, industrial inspection ultimately depends on whether critical features are reliably detected and measured. Figure~\ref{fig:downstream_ndt} evaluates three downstream tasks quantitatively, and Fig.~\ref{fig:nozzle_seg} visualizes automated hole segmentation under extreme sparsity.

\textbf{Defect detection.} Figure~\ref{fig:downstream_ndt}(a) aggregates FROC curves over all 16 micro-cavities across five view budgets ($K = 40$--$120$). At 0.5 false positives per slice, Q-SVS (CIM) and Q-SVS (SA) reach recalls of 87.5\% and 84.8\%, respectively, compared with 81.5\% for VCLS, 80.0\% for QR-Manohar, and 72.5\% for both uniform sampling and DEIM. Across the entire false-positive range, both Q-SVS curves lie above all baselines, with hardware selection achieving the highest recall and outperforming uniform sampling by 15 percentage points.

\textbf{Hole diameter measurement.} Figure~\ref{fig:downstream_ndt}(b) reports the MAE across the 36 nozzle cooling holes. At $K = 40$, uniform sampling incurs an error of 0.413~mm, whereas VCLS and Q-SVS (SA) reduce the error to 0.265~mm and 0.262~mm. At $K = 120$, Q-SVS (SA) and Q-SVS (CIM) reach 0.043~mm and 0.041~mm, which are 19\% and 23\% lower than the 0.053~mm error of VCLS and correspond to only about 2\% of the mean hole diameter. Q-SVS (CIM) achieves the lowest sizing error among all methods at both $K = 80$ and $K = 120$.

\textbf{Hole segmentation.} Figure~\ref{fig:downstream_ndt}(c) and Fig.~\ref{fig:nozzle_seg} present quantitative counts and spatial overlays on the nozzle at $K = 40$, where projections represent only 3.8\% of the full scan. Uniform sampling misses 19 holes and matches only 17; DEIM and QR-Manohar match 31 and 27 holes, respectively; VCLS matches $33.2 \pm 1.3$ holes on average; and Q-SVS (SA) matches $34.0 \pm 0.7$. Q-SVS (CIM) segments all 36 cooling holes without a single miss, and all 10 hardware samples produce the same complete result. Even though VCLS and both Q-SVS variants have comparable global NRMSE at $K = 40$, the hardware-selected views preserve every cooling hole intact, which is more practical for feature-oriented industrial CT.

\subsection{Validation of the Q-SVS Loss}

Section~3.1 proves that the Q-SVS loss never underestimates the optimal subset error, which coincides with VCL. Denoting the objective value of Eq.~(\ref{eq:qubo}) on subset $S$ by $E(S)$, we test this upper-bound property on selected subsets and examine whether minimizing $E(S)$ yields better view sets even under the VCL metric itself.

Figure~\ref{fig:surrogate_vcl}(a) plots 70 nozzle view subsets spanning seven budgets ($K = 40$--$200$), generated from 5 runs each of VCLS and Q-SVS (SA). Every point lies strictly below the identity line $E(S) = \mathrm{VCL}(S)$, confirming Eq.~(\ref{eq:upper_bound}) without exception. The Q-SVS loss achieves a correlation coefficient of 0.9985 with VCL and 0.9913 with final reconstruction NRMSE, showing that it reliably reflects reconstruction quality. On subsets selected by Q-SVS (SA), $E(S)$ exceeds $\mathrm{VCL}(S)$ by only 2.2\%--7.0\% on average, showing that one-shot expected-error weights closely approximate per-subset optimal weights.

Figure~\ref{fig:surrogate_vcl}(b) compares the two methods directly on VCL. Although VCL is the exact optimization objective of VCLS, Q-SVS (SA) achieves a mean VCL equal to or lower than VCLS across all 15 test cases ($K = 40$--$120$), with reductions of up to 10.3\%. Because VCLS solves a linear system at every step, it relies on random subsampling and monotonic local swaps; by contrast, the low evaluation cost of Q-SVS allows SA to explore the search space thoroughly and escape local minima.

\subsection{Stability and Runtime}

\textbf{Multi-run variability.} Figure~\ref{fig:stab_runtime}(a) shows the multi-run results on the nozzle. Because VCLS incorporates random subsampling, its results can fluctuate noticeably across seeds: at $K = 80$, one of the five runs reaches an NRMSE of 0.1706 with a standard deviation of 0.0121, whereas Q-SVS (SA) reduces the standard deviation to 0.0028 and keeps the worst run at 0.1506. At $K = 40$, the standard deviation drops from 0.0069 to 0.0034. At $K = 120$, both solvers exhibit similar spread (0.0022 vs. 0.0023), while Q-SVS (SA) achieves lower error overall. Because a scan plan is reused across an entire production batch once determined, avoiding poor outlier plans is as important as reducing the mean error. Across 10 samples from a single hardware job, Q-SVS (CIM) achieves a standard deviation of only 0.0002--0.0004, demonstrating strong sampling repeatability.

\textbf{Classical solving speed.} Figure~\ref{fig:stab_runtime}(b) compares selection runtimes on the nozzle. The official Python implementation of VCLS grows from 1.90~s at $K = 40$ to 153.75~s at $K = 200$. To remove programming-language overhead, we reimplement VCLS in C++ using rank-2 Sherman--Morrison--Woodbury (SMW) updates, reducing runtime to 0.041--7.67~s, yet its cost still climbs sharply with $K$. In Q-SVS (SA), the cost of each trial swap is independent of $K$; only accepted swaps and terminal optimality checks increase slightly with $K$, keeping total runtime within 0.33--0.53~s. Q-SVS (SA) surpasses C++ VCLS starting at $K = 80$ and runs about 14 times faster at $K = 200$.

\textbf{Speed advantage of optical quantum solving.} The CIM reduces runtime further to the millisecond scale. Across $K = 40$, 80, 120, 160, and 200, the total optical evolution time is 24.6, 17.8, 21.2, 27.1, and 16.7~ms, respectively, running 13--32 times faster than classical SA. Relative to C++ VCLS, Q-SVS (CIM) is faster at every budget and achieves an acceleration of about 460 times at $K = 200$. Optical evolution time also does not grow with the view budget: as $K$ rises from 40 to 200, classical annealing runtime increases by 60\%, while the speedup of Q-SVS (CIM) over classical annealing increases from 13 to 32 times.

These hardware timings already include multi-batch execution imposed by the 550-spin device limit, requiring 3 batches at $K = 40$ and 80 and 4 batches at $K = 120$, 160, and 200. Per batch, optical evolution takes only 4.2--8.2~ms on average. As hardware spin capacity expands and fewer batches are needed, total runtime can decrease by several additional factors, as analyzed in Section~5.

\begin{table}[t]
  \centering
  \caption{Ablation of Q-SVS loss components on the real nozzle (NRMSE / matched holes out of 36). Stochastic variants report the mean over 5 seeds, with best values in bold.}
  \label{tab:ablation_loss}
  \scriptsize
  \setlength{\tabcolsep}{3.6pt}
  \begin{tabular}{@{}lccc@{}}
    \toprule
     & \multicolumn{3}{c}{Real Nozzle (NRMSE$\downarrow$ / Matched$\uparrow$)} \\
    \cmidrule(l){2-4}
    Model Variant & $K{=}40$ & $K{=}80$ & $K{=}120$ \\
    \midrule
    w/o Coupling ($J_{ij}{=}0$) & \makebox[2.58em][r]{0.6340}\,/\,\makebox[1.90em][c]{0.0} & \makebox[2.58em][r]{0.5772}\,/\,\makebox[1.90em][c]{3.0} & \makebox[2.58em][r]{0.5349}\,/\,\makebox[1.90em][c]{1.0} \\
    w/o Calib.\ ($\beta_i{=}g_i/(KR_{ii})$) & \makebox[2.58em][r]{0.6017}\,/\,\makebox[1.90em][c]{1.0} & \makebox[2.58em][r]{0.5386}\,/\,\makebox[1.90em][c]{3.0} & \makebox[2.58em][r]{0.4278}\,/\,\makebox[1.90em][c]{9.0} \\
    Uniform Weight ($\beta_i{\equiv}\bar{\beta}$) & \makebox[2.58em][r]{0.2256}\,/\,\makebox[1.90em][c]{33.8} & \makebox[2.58em][r]{0.1484}\,/\,\makebox[1.90em][c]{35.8} & \makebox[2.58em][r]{0.1273}\,/\,\makebox[1.90em][c]{\textbf{36.0}} \\
    \midrule
    Full Q-SVS (SA) & \makebox[2.58em][r]{\textbf{0.2199}}\,/\,\makebox[1.90em][c]{\textbf{34.0}} & \makebox[2.58em][r]{\textbf{0.1471}}\,/\,\makebox[1.90em][c]{\textbf{36.0}} & \makebox[2.58em][r]{\textbf{0.1252}}\,/\,\makebox[1.90em][c]{\textbf{36.0}} \\
    \bottomrule
  \end{tabular}
\end{table}

\begin{table}[t]
  \centering
  \caption{Ablation of classical solvers on the real nozzle ($|\Delta K|$ / energy gap in \%). Here $|\Delta K|$ is the mean cardinality deviation before repair, penalty weights are expressed in multiples of $\max_i |h_i|$, and all values are 5-seed means with lowest energy gaps in bold.}
  \label{tab:ablation_solver}
  \scriptsize
  \setlength{\tabcolsep}{3.0pt}
  \begin{tabular}{@{}lccc@{}}
    \toprule
     & \multicolumn{3}{c}{Real Nozzle ($|\Delta K|\downarrow$ / $E_{\text{gap}}$\%$\downarrow$)} \\
    \cmidrule(l){2-4}
    Solver Variant & $K{=}40$ & $K{=}80$ & $K{=}120$ \\
    \midrule
    Penalty-SA ($0.02\times$) & \makebox[1.45em][r]{3.9}\,/\,\makebox[2.95em][r]{+4.7} & \makebox[1.45em][r]{2.0}\,/\,\makebox[2.95em][r]{+9.2} & \makebox[1.45em][r]{1.0}\,/\,\makebox[2.95em][r]{+12.9} \\
    Penalty-SA ($0.10\times$) & \makebox[1.45em][r]{1.0}\,/\,\makebox[2.95em][r]{+12.3} & \makebox[1.45em][r]{0.0}\,/\,\makebox[2.95em][r]{+7.7} & \makebox[1.45em][r]{0.0}\,/\,\makebox[2.95em][r]{+25.8} \\
    Penalty-SA ($0.50\times$) & \makebox[1.45em][r]{0.0}\,/\,\makebox[2.95em][r]{+23.0} & \makebox[1.45em][r]{0.0}\,/\,\makebox[2.95em][r]{+50.6} & \makebox[1.45em][r]{0.0}\,/\,\makebox[2.95em][r]{+75.7} \\
    Penalty-SA ($2.00\times$) & \makebox[1.45em][r]{0.0}\,/\,\makebox[2.95em][r]{+59.4} & \makebox[1.45em][r]{0.0}\,/\,\makebox[2.95em][r]{+95.3} & \makebox[1.45em][r]{0.0}\,/\,\makebox[2.95em][r]{+111.3} \\
    Greedy 1-Swap & \makebox[1.45em][r]{0.0}\,/\,\makebox[2.95em][r]{+0.6} & \makebox[1.45em][r]{0.0}\,/\,\makebox[2.95em][r]{+1.8} & \makebox[1.45em][r]{0.0}\,/\,\makebox[2.95em][r]{+7.0} \\
    \midrule
    Swap-SA [Q-SVS (SA)] & \makebox[1.45em][r]{0.0}\,/\,\makebox[2.95em][r]{\textbf{+0.2}} & \makebox[1.45em][r]{0.0}\,/\,\makebox[2.95em][r]{\textbf{+0.5}} & \makebox[1.45em][r]{0.0}\,/\,\makebox[2.95em][r]{\textbf{+3.1}} \\
    \bottomrule
  \end{tabular}
\end{table}

\begin{table}[t]
  \centering
  \caption{Ablation of CIM hardware mapping strategies on the real nozzle at $K = 40$ using the same batch of 405 candidate views (10 samples per variant). Energy gaps use the same reference as Table~\ref{tab:ablation_solver}, with the lowest gap in bold, and SD denotes standard deviation.}
  \label{tab:ablation_cim}
  \scriptsize
  \setlength{\tabcolsep}{7.5pt}
  \begin{tabular}{@{}lcc@{}}
    \toprule
     & \multicolumn{2}{c}{Real Nozzle ($K{=}40$)} \\
    \cmidrule(l){2-3}
    CIM Variant & $|\Delta K|\downarrow$ & $E_{\text{gap}}$\% (Mean$\pm$SD)$\downarrow$ \\
    \midrule
    Penalty-CIM ($\lambda{=}1{\times}10^{-4}$) & \makebox[1.85em][r]{10.3} & \makebox[2.45em][r]{+27.3}\,$\pm$\,\makebox[1.85em][l]{4.1} \\
    Penalty-CIM ($\lambda{=}5{\times}10^{-4}$) & \makebox[1.85em][r]{19.9} & \makebox[2.45em][r]{+23.6}\,$\pm$\,\makebox[1.85em][l]{12.5} \\
    Penalty-CIM ($\lambda{=}2{\times}10^{-3}$) & \makebox[1.85em][r]{26.6} & \makebox[2.45em][r]{+55.4}\,$\pm$\,\makebox[1.85em][l]{70.4} \\
    Penalty-CIM ($\lambda{=}5{\times}10^{-3}$) & \makebox[1.85em][r]{3.4} & \makebox[2.45em][r]{+36.6}\,$\pm$\,\makebox[1.85em][l]{5.4} \\
    Penalty-Free $\mu^*$ ($r{=}1$) & \makebox[1.85em][r]{16.3} & \makebox[2.45em][r]{+11.6}\,$\pm$\,\makebox[1.85em][l]{0.4} \\
    \midrule
    Q-SVS (CIM) ($\mu^*$, Full) & \makebox[1.85em][r]{3.4} & \makebox[2.45em][r]{\textbf{+8.3}}\,$\pm$\,\makebox[1.85em][l]{\textbf{0.8}} \\
    \bottomrule
  \end{tabular}
\end{table}

\subsection{Ablation Studies}

\textbf{Components of the loss function.} Table~\ref{tab:ablation_loss} removes the three components of the Q-SVS loss one at a time. Removing the quadratic coupling ($J_{ij} = 0$) leaves only single-view information, causing selected views to cluster along a few directions; NRMSE rises above 0.53 and at most 3 of the 36 holes are matched. Replacing calibrated weights with overlap-free weights $\beta_i = g_i/(K R_{ii})$ similarly fails. Retaining expected-error calibration while forcing all views to share a uniform mean weight $\bar{\beta}$ already approaches full-model accuracy, and per-view calibration adds a further 0.9\%--2.5\% improvement. Both pairwise coupling and expected-error calibration are therefore essential, while per-view weighting refines accuracy further.

\textbf{Classical solvers.} Table~\ref{tab:ablation_solver} compares classical solvers on the same Q-SVS loss. All annealing variants share the same budget (8 chains of 750 sweeps), energy gaps are measured against an independent high-budget reference (128 chains of 5000 sweeps), and any infeasible sample is repaired to cardinality $K$ before computing its energy gap. Penalty-based annealing cannot easily balance constraint satisfaction and solution quality: a penalty factor of $0.02\times$ fails to satisfy $K$ across all budgets, whereas $0.50\times$ and $2.00\times$ enforce feasibility at the expense of energy gaps reaching 23.0\%--111.3\%. Greedy 1-swap search preserves cardinality automatically, yet its energy gap climbs to 7.0\% at $K = 120$. Without any penalty parameter, Q-SVS (SA) achieves the lowest energy gap across all three budgets, reaching 0.2\%, 0.5\%, and 3.1\%.

To isolate the speed contribution of the loss formulation itself, we compare VCL and the Q-SVS loss under the exact same search strategy, namely single-start greedy descent swaps implemented in C++. Even including QUBO construction time, switching from VCL to the Q-SVS loss accelerates solving by factors of 1.4, 14, 72, and 186 at $K = 40$, 80, 120, and 200, confirming that the formulation advantage widens rapidly as the view budget grows.

\textbf{Hardware mapping.} Table~\ref{tab:ablation_cim} compares hardware mapping schemes on the physical CIM using the same batch of 405 candidate views from the nozzle at $K = 40$. Penalty encoding produces energy gaps of at least 23.6\% across all four tested values of $\lambda$. Even at $\lambda = 5 \times 10^{-3}$, where cardinality deviation drops to 3.4, the uniform coupling offset masks true inter-view differences and leaves a 36.6\% energy gap. Switching to the linear bias $\mu^*$ lowers the energy gap to 11.6\%, although encoding all linear terms through a single reference spin ($r = 1$) leaves a cardinality deviation of 16.3 after quantization. The full mapping distributes linear terms across 140 reference spins and applies the uniform coupling shift, lowering the cardinality deviation to 3.4 and the energy gap to 8.3\%. Across the full multi-batch run in the main experiment, taking the best sample further lowers the energy gap to 4.7\%.

\section{Discussion}

\textbf{Implications for inspection planning.} Q-SVS converts the prior geometry of a part into two reusable quantities, the information vector $g$ and the redundancy matrix $R$. Both are computed once per part design; changing the view budget requires solving only one linear system and one QUBO. A scan plan can therefore be stored and reused alongside part manufacturing specifications. On the fuel nozzle, cutting projections from 1050 to 40 reduces acquisition by 96\% while hardware-selected views still segment all 36 cooling holes; when dimensional hole sizing is required, choosing $K = 120$ lowers the mean diameter error to about 0.04~mm. View budgets can thus be chosen for each inspection objective instead of relying on a single dense protocol. Fast view selection also makes repeated planning practical, enabling engineers to compare multiple budgets for one part or generate scan plans in bulk across part families.

\textbf{Potential of optical quantum solving.} These results show that CIMs can already solve practical three-dimensional CT view selection problems with accuracy matching classical solvers and optical evolution times more than an order of magnitude shorter. Substantial room remains for further speedup. In the present experiments, hardware runtime sums 3--4 batches because the device accommodates 550 spins at once. Encoding all 1050 nozzle candidates together with 140 reference spins requires roughly 1200 spins in a single shot, well within the scale of reported 2000-spin and 100,000-spin CIMs~\cite{inagaki2016,honjo2021}. With single-shot execution maintaining the observed per-batch average of 4.2--8.2~ms, total evolution time drops below 10~ms, raising the speedup over classical SA from 13--32 times to 40--128 times. Because classical runtime grows with the view budget whereas optical evolution time does not, the advantage of optical quantum hardware is expected to grow with problem scale. For multi-orientation or non-circular trajectories where candidate view pools multiply, millisecond-scale solving becomes particularly attractive and makes online scan planning feasible.

\textbf{Tolerance to reference geometry.} Q-SVS relies only on an approximate reference geometry. In our simulations, introducing a $1.5^\circ$ rotation and spatial translation between the CAD reference and the inspected part does not impair view selection, indicating tolerance to practical fixture misalignment. When a CAD model is unavailable, a quick prescan with a few views can supply the reference volume; as VCLS shows, even a reference reconstructed from 8 uniform views yields a 40-view plan that clearly outperforms uniform sampling~\cite{lin2026vcls}.

\section{Conclusion}

This paper presents Q-SVS, a QUBO-based sparse-view selection method for industrial CT. Derived directly from reconstruction error, the Q-SVS loss encodes single-view information in its linear term and pairwise redundancy in its quadratic term, with all view weights calibrated in one step via expected-error minimization. To satisfy the fixed view budget without quadratic penalties, we develop a cardinality-preserving classical swap annealing solver and a penalty-free CIM mapping, achieving the first physical execution of three-dimensional CT view selection on a 550-spin CIM. Across two simulated phantoms and one real fuel nozzle, Q-SVS achieves the lowest mean reconstruction error, and only 3.8\% of the full-scan views selected on hardware suffice to segment all 36 cooling holes of the nozzle. Optical evolution requires 16.7--27.1~ms, running 13--32 times faster than classical SA with potential for further reduction on larger hardware. Future work will incorporate part orientation~\cite{lin2026evcl} and non-circular trajectories into the candidate space and realize single-shot solving on larger-scale CIMs.

\section*{Declaration of competing interest}

The authors declare that they have no known competing financial interests or personal relationships that could have appeared to influence the work reported in this paper.

\section*{Data availability}

The real metallic fuel nozzle CT dataset is publicly available from the Oak Ridge National Laboratory repository~\cite{ornl2025} (DOI: 10.13139/\allowbreak ORNLNCCS/\allowbreak 2568789). The simulated phantom data and code supporting the findings of this study are available from the corresponding author upon reasonable request.

\section*{Acknowledgements}

This work is supported by the National Natural Science Foundation of China (General Program, Grant No.~12675404). The authors also thank Beijing QBoson Quantum Technology Co., Ltd. (QBoson) for providing access to the SPQC-550 coherent Ising machine.

\bibliographystyle{elsarticle-num}
\bibliography{references}

\end{document}